\documentclass[aps,prd,twocolumn,superscriptaddress,nofootinbib]{revtex4-2}
\usepackage{amsmath}
\usepackage{graphicx}
\usepackage[colorlinks=true,linkcolor=blue,citecolor=blue,urlcolor=blue]{hyperref}
\newcommand{\gppn}{\gamma_{\rm PPN}}
\newcommand{\lint}{\lambda_{\rm int}}
\newcommand{\kext}{\kappa_{\rm ext}}

\begin{document}

\title{Testing general relativity inside massive galaxies with resolved stellar kinematics and the first Euclid strong lenses}

\author{Jing-Zhao Qi}
\affiliation{Department of Physics \& Liaoning Key Laboratory of Cosmology and Astrophysics, College of Sciences, Northeastern University, Shenyang 110819, China}

\author{Xin Zhang}
\email{Contact author: zhangxin@mail.neu.edu.cn}
\affiliation{Department of Physics \& Liaoning Key Laboratory of Cosmology and Astrophysics, College of Sciences, Northeastern University, Shenyang 110819, China}
\affiliation{MOE Key Laboratory of Data Analytics and Optimization for Smart Industry, Northeastern University, Shenyang 110819, China}
\affiliation{National Frontiers Science Center for Industrial Intelligence and Systems Optimization, Northeastern University, Shenyang 110819, China}

\begin{abstract}
General relativity predicts that light and slowly moving matter respond to the same gravitational potential. It is confirmed to a few parts in $10^5$ in the Solar System but only at the 4--10\% level inside galaxies, where earlier tests relied on simplified stellar dynamics. Here we analyse 50 SLACS and SL2S strong lenses, 12 with spatially resolved stellar kinematics, and 228 lens candidates from the first Euclid catalogue with DESI and SDSS spectroscopy. Our hierarchical analysis includes axisymmetric corrections to spherical Jeans models, line-of-sight structure and spectroscopic calibration. The data measure the ratio of lensing to dynamical mass, $(1+\gppn)/(2\lint)=0.964^{+0.033}_{-0.029}$ (statistical) $\pm0.022$ (systematic), with $\lint$ the internal mass sheet of the lenses. For pure power-law deflectors this gives a post-Newtonian parameter $\gppn=0.927^{+0.065}_{-0.058}$ (statistical) $\pm0.044$ (systematic), consistent with general relativity. This holds for constant orbital anisotropy, whereas Osipkov--Merritt anisotropy, disfavoured with $\Delta\ln L=3.8$, gives $1.07\pm0.07$. If general relativity holds, the same ratio corresponds to an internal mass sheet that would raise the Hubble constant inferred from power-law models of similar time-delay lenses by $4\pm4$\%. The resolved kinematics carry the constraint, and the Euclid lenses test its consistency. Integral-field follow-up of 100 Euclid lenses would reduce the statistical error below the systematic error.
\end{abstract}

\maketitle

\section{Gravity on galaxy scales}

In metric theories of gravity the parametrized post-Newtonian (PPN) parameter $\gppn$ measures how much space curvature is produced by unit rest mass\cite{Will:2014kxa}. Light is deflected by the sum of the two metric potentials, whereas non-relativistic stars move in the time-time potential alone, so a comparison between lensing and dynamical masses of the same object tests whether $\gppn$ takes its general-relativistic value of unity. The Shapiro delay of the Cassini spacecraft gives $\gppn-1=(2.1\pm2.3)\times10^{-5}$ \cite{Bertotti:2003rm}, but this bound applies to the Solar System. Gravitational waves test the speed and the propagation of tensor perturbations\cite{LIGOScientific:2017zic,Gong:2021jgg}, which is complementary to the relation between the two potentials considered here. On cosmological scales, galaxy and cosmic microwave background lensing have been used to test the deflection of light by large-scale structure\cite{Du:2026cly}. Scalar-tensor and other modified-gravity theories invoked to explain the accelerated expansion of the Universe must hide their extra forces in the Solar System through screening mechanisms, while they may remain active on larger scales\cite{Joyce:2014kja,Burrage:2017qrf}. The recent preference of DESI baryon acoustic oscillation data for evolving dark energy\cite{DESI:2025zgx,Li:2026asg,Li:2025vuh} has renewed interest in such theories. Massive elliptical galaxies are deep in the screened regime of chameleon-type theories, but in scalar-tensor theories beyond Horndeski the Vainshtein screening is broken inside matter, which produces a difference between the potentials felt by light and by stars inside galaxies\cite{Kobayashi:2014ida,Dima:2017pwp}. A lensing and dynamics comparison measures an effective value of this difference within about one effective radius, and in the absence of a sharp prediction for its size it is a null test of general relativity on these scales.

Strong gravitational lensing by massive elliptical galaxies offers a test on kiloparsec scales\cite{Shajib:2022con}. The Einstein radius fixes the projected mass that deflects light, the stellar velocity dispersion measures the mass felt by stars, and their ratio scales as $(1+\gppn)/2$ for a given mass model\cite{Treu:2004wt,Bolton:2006yz}. Population tests with single-aperture dispersions of 15 to 135 lenses from the Sloan Lens ACS Survey and related samples have found $\gppn$ consistent with unity with uncertainties of 4--10\%\cite{Bolton:2006yz,Schwab:2009nz,Cao:2017nnq,Liu:2021xvc,Wei:2022rcb,Lian:2022iwh,Du:2026yek,Wu:2026svr,Zheng:2026tnu}. All of them describe the stellar orbits with spherical Jeans models and a constant anisotropy, which in most cases is fixed by an external prior, and most of them do not include the convergence of structure along the line of sight. The nearby lens ESO~325-G004, modelled with axisymmetric Jeans models and resolved MUSE kinematics, gives $\gppn=0.97\pm0.09$ \cite{Collett:2018gpf}, and time-delay lenses give uncertainties of about 20\%\cite{Yang:2020eoh,Liu:2023ulr,Guo:2026tfr}. The precision of these tests is set less by the number of lenses than by how well the mass profile and the stellar orbits of the deflectors are modelled, because the velocity dispersion depends on the slope of the mass profile and on the anisotropy of the orbits as strongly as on $\gppn$.

The Euclid mission has begun to deliver strong lenses in the large numbers that had been forecast\cite{Euclid:2024yrr,Collett:2015roa,Euclid:2026ulx}, and the Dark Energy Spectroscopic Instrument (DESI) provides velocity dispersions for many of them\cite{DESI:2016fyo,DESI:2022xcl,DESI:2025fxa,Moustakas:2026gzf}. At the same time the Time-Delay COSMOgraphy (TDCOSMO) collaboration has released spatially resolved kinematics, external convergence estimates and axisymmetric dynamical corrections for galaxy--galaxy lenses of the Sloan Lens ACS Survey (SLACS)\cite{Bolton:2008xf} and the Strong Lensing Legacy Survey (SL2S)\cite{Sonnenfeld:2013xga}, part of which it uses to calibrate the mass profiles of time-delay lenses\cite{TDCOSMO:2025dmr,Knabel:2024ogk,Huang:2025vcw}. Here we combine 50 of these lenses, 12 of them with Keck Cosmic Web Imager (KCWI)\cite{Morrissey2018arXiv180710356} integral-field kinematics, with 228 grade A and B lens candidates from the first Euclid lens catalogue that have DESI or SDSS velocity dispersions, in a hierarchical analysis that was blinded during its development. We show that resolved kinematics carry the constraint, that the dynamical model of the galaxies rather than the statistics dominates the systematic error, and that the result is equivalently a measurement of the internal mass sheet that limits time-delay cosmography. This work extends the treatment of systematic errors in galaxy-scale tests of general relativity, and it quantifies what integral-field follow-up of Euclid lenses would add.

\section{What lensing and stellar kinematics measure}

For a lens whose mass density is a power law $\rho\propto r^{-\gamma}$, transformed by an internal mass sheet, the predicted line-of-sight velocity dispersion at a given Einstein radius and distance ratio obeys $\sigma^2\propto \lint\,(1-\kext)\,2/(1+\gppn)$ (Sec.~\ref{sec:methods}). Here $\kext$ is the convergence produced by structure along the line of sight, which we take from the TDCOSMO estimates where available, and $\lint$ describes an internal mass sheet, i.e., a departure of the projected mass profile from a pure power law that leaves the lensing observables unchanged\cite{Falco:1985,Schneider:2013sxa}, with $\lint>1$ meaning that the stars feel more mass than a power law implies. The data therefore determine the ratio $q\equiv(1+\gppn)/(2\lint)$ and cannot separate its two factors. Within this model the degeneracy is exact, and it is the same mass-sheet transformation that limits time-delay measurements of the Hubble constant\cite{TDCOSMO:2025dmr,Birrer:2020tax}.

\begin{figure*}
\centering
\includegraphics[width=\textwidth]{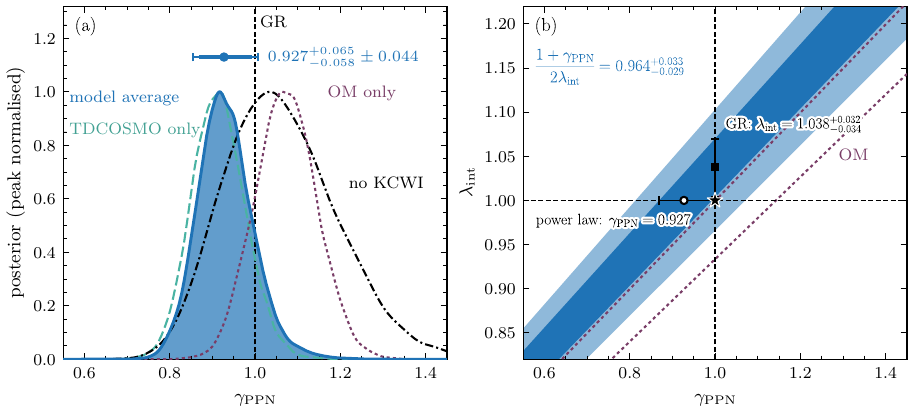}
\caption{The galaxy-scale test of general relativity and the quantity it measures. (a) Posterior of $\gppn$ for the model average over the two anisotropy families (filled blue), for the TDCOSMO lenses alone (dashed green), without KCWI kinematics (black dash-dotted) and for Osipkov--Merritt anisotropy alone (purple dotted), which has a weight of 0.021 in the average. The blue error bar shows the median with the 68\% statistical interval (thick) and the statistical plus systematic error (thin). The vertical dashed line marks general relativity. (b) The data constrain $(1+\gppn)/(2\lint)$, shown as the 68\% and 95\% bands for the model average (blue) and the 68\% band for Osipkov--Merritt anisotropy (purple dotted lines). The open circle on $\lint=1$ is the result for power-law lenses, the square on $\gppn=1$ the internal mass sheet corresponding to general relativity, and the star general relativity with power-law lenses.}
\label{fig:result}
\end{figure*}

Our analysis models each galaxy with a power-law total mass, Sérsic light profiles measured from imaging, spherical anisotropic Jeans dynamics multiplied by the TDCOSMO axisymmetric correction factors, and population distributions for the mass slope, the orbital anisotropy and the intrinsic scatter (Sec.~\ref{sec:methods}). Combining the two anisotropy families described below, we obtain \mbox{$q=0.964^{+0.033}_{-0.029}$}, i.e., for power-law mass profiles the dynamical mass exceeds the lensing mass by about 4\%, with a statistical precision of 3.2\%. Fig.~\ref{fig:result} shows the two readings of this number. If the deflectors are pure power laws ($\lint=1$), it gives
\begin{equation}
\gppn=0.927^{+0.065}_{-0.058}\,(\mathrm{stat})\pm0.044\,(\mathrm{sys}),
\label{eq:main}
\end{equation}
which lies below the general-relativistic value by slightly less than the combined error. If instead general relativity holds, the same data give $\lint=1.038^{+0.032}_{-0.034}\,(\mathrm{stat})\pm0.023\,(\mathrm{sys})$, i.e., the mass profiles of these massive ellipticals depart from a pure power law by about 4\% in the mass-sheet sense. Because the Hubble constant inferred from time delays scales with $\lint$, such a mass sheet raises the value obtained with power-law lens models by the same fraction\cite{Birrer:2020tax,Qi:2022sxm}. A shift of this size matters because strong lensing is among the late-Universe probes whose combination is forecast to measure the Hubble constant to better than one per cent\cite{Wu:2022dgy}. TDCOSMO infers $\lint=1.03\pm0.04$, assuming general relativity, from time-delay lenses combined with 15 SLACS and SL2S lenses\cite{TDCOSMO:2025dmr}. Thirteen of these are in our sample, including 11 of the 12 with KCWI kinematics, so the agreement is a consistency check between two analyses that share their most informative kinematics rather than an independent measurement. Lens samples of this kind are used, under the assumption of general relativity, to constrain cosmological distance ratios and the spatial curvature through the distance sum rule\cite{Rasanen:2014mca,Qi:2018aio,Wang:2019yob} and to test the distance duality relation\cite{Qi:2024acx}, so their lensing and dynamical masses must be consistent for these applications to hold. Neither reading is privileged by the data. The conditional statement on $\gppn$ is what earlier galaxy-scale tests reported, and the conditional statement on $\lint$ is the one relevant for the Hubble constant.

\section{Resolved kinematics carry the constraint}

\begin{figure*}
\centering
\includegraphics[width=\textwidth]{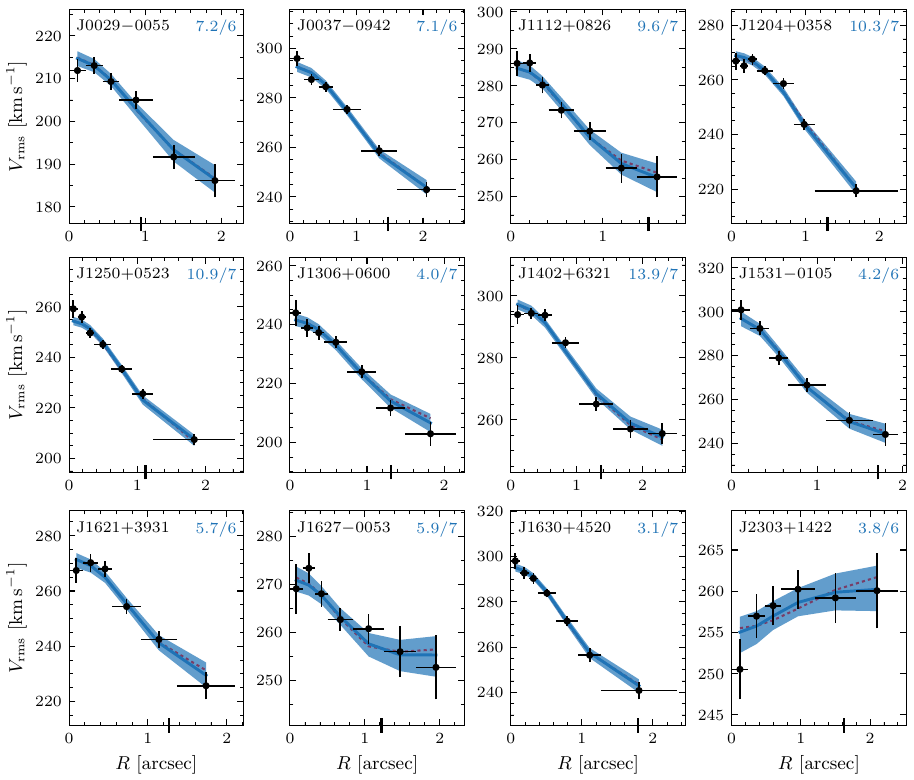}
\caption{Spatially resolved kinematics of the 12 KCWI lenses. Black points show the root-mean-square velocity in each annulus, with horizontal bars marking the annulus and vertical bars the diagonal errors. The blue band and line show the 68\% interval and median of the model profile for constant anisotropy, and the purple dotted line the median for Osipkov--Merritt anisotropy. The numbers give the posterior-mean shape $\chi^2$ and the number of annuli, and the tick on the lower axis marks the Einstein radius. }
\label{fig:kcwi}
\end{figure*}

\begin{figure*}
\centering
\includegraphics[width=\textwidth]{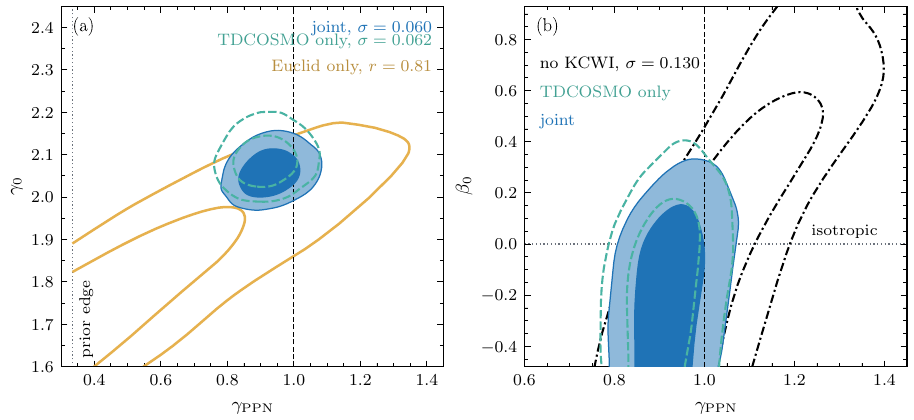}
\caption{Where the constraint on $\gppn$ comes from. 68\% and 95\% credible regions. (a) $\gppn$ against the mean mass slope $\gamma_0$ for the Euclid lenses alone (orange lines), the TDCOSMO lenses alone (dashed green) and both (filled blue). The dotted line marks the lower prior bound on $\gppn$. (b) $\gppn$ against the mean anisotropy $\beta_0$ without KCWI kinematics (black dash-dotted), for the TDCOSMO lenses alone (dashed green) and for both samples (filled blue). The quoted $\sigma$ are half-widths of the 68\% intervals of $\gppn$.}
\label{fig:degen}
\end{figure*}

The KCWI profiles determine where the information comes from. Fig.~\ref{fig:kcwi} shows that the power-law model with constant anisotropy describes all 12 radial profiles, with a shape $\chi^2=85.7$ for 67 degrees of freedom ($p=0.06$) after the amplitude of each profile is allowed to scatter as in the model. The variation of the dispersion with radius constrains the mass slope of each galaxy and, together with the imaging slopes, breaks the degeneracy between $\gppn$ and the orbital anisotropy. Removing the KCWI data doubles the uncertainty, to $\sigma(\gppn)=0.130$ (Fig.~\ref{fig:degen}b).

\begin{figure*}
\centering
\includegraphics[width=\textwidth]{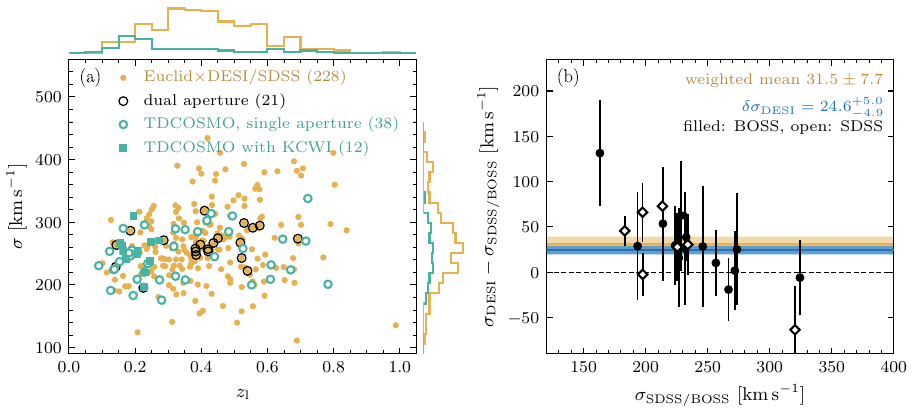}
\caption{Lens samples and the DESI velocity-dispersion offset. (a) Lens redshift and single-aperture velocity dispersion of the Euclid lenses (orange), the TDCOSMO lenses with single-aperture kinematics (open green circles) and with KCWI kinematics (filled green squares), with the dual-aperture Euclid lenses outlined. (b) Difference between DESI and SDSS or BOSS dispersions for the 21 dual-aperture lenses (filled symbols for BOSS and open symbols for SDSS), with the weighted mean (orange band) and the hierarchical estimate of the offset (blue band).}
\label{fig:samples}
\end{figure*}

The Euclid lenses enter differently. They lack source redshifts, which we marginalize over a population prior, and slope measurements, so their velocity dispersions constrain only a combination of $\gppn$ and the mean mass slope $\gamma_0$. On their own they give $\gppn$ and $\gamma_0$ correlated with a coefficient of 0.81 and truncated by the prior on $\gppn$ (Fig.~\ref{fig:degen}a), and adding them to the TDCOSMO lenses changes the width of the $\gppn$ posterior from 0.062 to 0.060. If the two samples are given separate mean slopes, the Euclid value is lower by $0.13\pm0.06$ and $\gppn$ moves to 0.895. The 21 Euclid lenses with both DESI and SDSS spectra calibrate the DESI velocity dispersions, which are higher than the SDSS and BOSS values by $31.5\pm7.7$ km\,s$^{-1}$, about 13\% (Fig.~\ref{fig:samples}). For the 17 of them that pass the lens-model criterion described in Sec.~\ref{sec:methods} the difference is $21.7\pm9.6$ km\,s$^{-1}$. The origin of the offset is unclear, so we keep it as a free parameter. Fixing it to zero moves $\gppn$ to 0.894. The present Euclid sample thus tests the consistency of the population model on new lenses selected by a different survey, while the precision comes from spatially resolved kinematics.

\section{Stellar dynamics dominates the systematic error}

\begin{figure*}
\centering
\includegraphics[width=\textwidth]{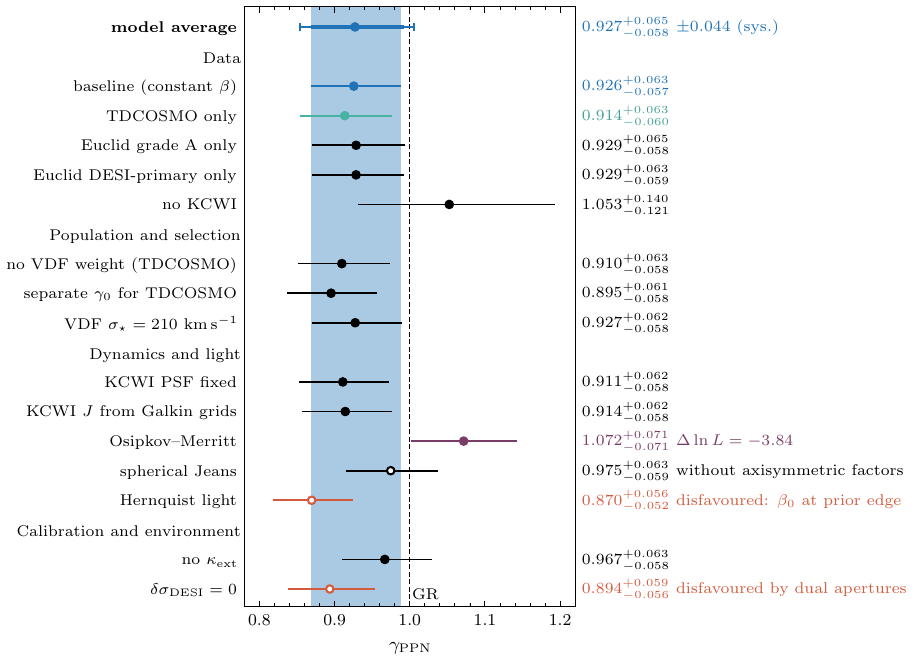}
\caption{Response of $\gppn$ to single analysis choices. Each row changes one choice of the baseline analysis (spherical Jeans models with axisymmetric correction factors, constant anisotropy). Points show posterior medians and lines 68\% intervals, with the values on the right. The top row is the model average with its statistical (thick) and statistical plus systematic (thin) error. The shaded band is the 68\% interval of the baseline and the dashed line general relativity. Open red points mark choices disfavoured by the data, and the open black point the spherical model without the axisymmetric correction.}
\label{fig:robust}
\end{figure*}

Fig.~\ref{fig:robust} summarizes how single analysis choices move $\gppn$. Changes in the selection of the Euclid lenses, the population model, the selection function and the treatment of the KCWI point-spread function move the result by about 0.03 or less. Removing the KCWI kinematics, discussed above, changes the information content of the data rather than an analysis choice. The analysis was blinded during its development, and modelling changes made after unblinding, chiefly the external convergence and the axisymmetric correction, moved $\gppn$ from 1.005 to its present value (Sec.~\ref{sec:methods}). Three choices about the dynamics and the environment of the lenses move it by more. Removing the axisymmetric correction factors from the spherical Jeans models raises $\gppn$ from 0.926 to 0.975. Oblate galaxies seen at typical inclinations show lower projected dispersions than spherical galaxies of the same mass\cite{Huang:2025vcw}, so a spherical model must lower the dynamical mass, i.e., raise $\gppn$, to fit the data. Omitting the external convergence raises $\gppn$ by 0.041, and the Hernquist light profile used in many earlier analyses lowers it by 0.056 but is disfavoured because it drives the mean anisotropy to the lower edge of its prior. The population tests listed in the introduction, which used spherical dynamics and a single anisotropy family, mostly with the anisotropy fixed and without external convergence, were therefore exposed to shifts comparable to their quoted uncertainties.

\begin{figure*}
\centering
\includegraphics[width=\textwidth]{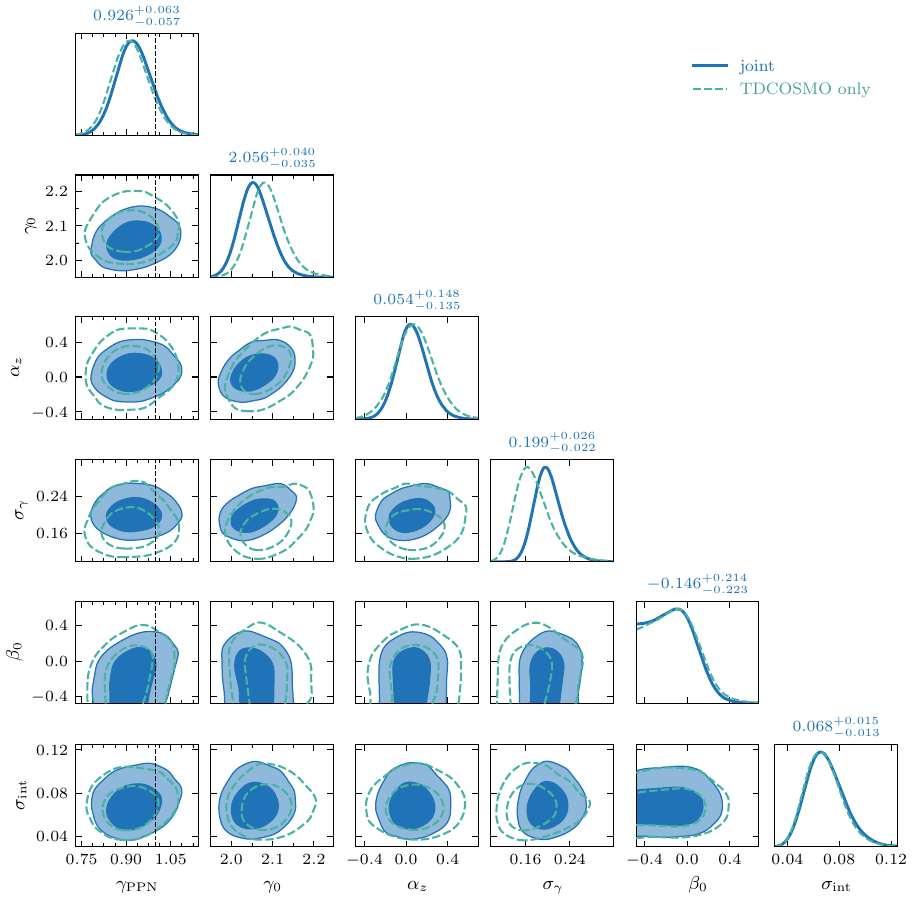}
\caption{Population parameters. 68\% and 95\% credible regions of six of the ten parameters for the joint fit (filled blue) and the TDCOSMO lenses alone (dashed green), with the medians and 68\% intervals of the joint fit above the diagonal. All ten parameters and their priors are listed in Table~\ref{tab:priors}.}
\label{fig:triangle}
\end{figure*}

The family of orbital anisotropy matters most. With Osipkov--Merritt anisotropy, in which orbits become radial outside an anisotropy radius, we obtain $\gppn=1.072\pm0.071$. Its maximum likelihood is lower than that of constant anisotropy by $\Delta\ln L=3.84$. Its best fit lies at the upper bound of the anisotropy radius, i.e., towards isotropic orbits, where its $\gppn$ decreases towards the constant-anisotropy value without reaching it within the prior, and the constant-anisotropy fit is consistent with isotropic orbits on average (Fig.~\ref{fig:triangle}). We combine the two families with weights proportional to their maximum likelihoods, 0.979 and 0.021, so the quoted result is in effect that of constant anisotropy. A weight of 0.1 or 0.5 for Osipkov--Merritt anisotropy would move it to 0.934 or 0.994.

\begin{figure*}
\centering
\includegraphics[width=0.75\textwidth]{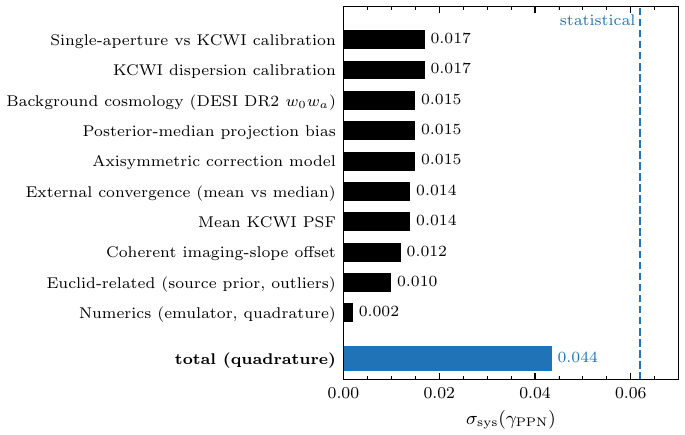}
\caption{Systematic-error budget of $\gppn$. One-standard-deviation contributions of the sources not covered by the posterior and their sum in quadrature (blue bar), compared with the statistical half-width of the result (dashed blue line).}
\label{fig:sys}
\end{figure*}

\begin{figure*}
\centering
\includegraphics[width=\textwidth]{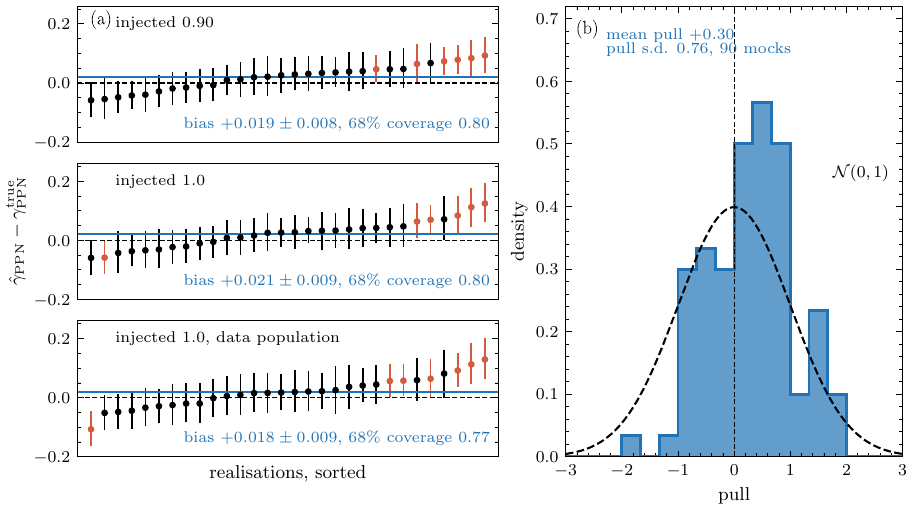}
\caption{End-to-end validation with simulated samples. (a) Recovered minus injected $\gppn$ for three ensembles of 30 realizations, sorted, with 68\% intervals. Red points mark intervals that miss the truth, and the blue line the mean offset. (b) Distribution of the pulls of all 90 realizations compared with a standard normal distribution (dashed).}
\label{fig:mocks}
\end{figure*}

The choices discussed so far change the model. The uncertain inputs of the baseline model form the systematic budget of Fig.~\ref{fig:sys}, which is therefore conditional on constant anisotropy and on the axisymmetric correction. The largest contributions are the absolute calibration of the KCWI and single-aperture dispersions, the model behind the axisymmetric correction, the background cosmology used for the distance ratios and a projection effect of marginalizing over the anisotropy population, each between 0.015 and 0.017. Their sum in quadrature, 0.044, is about 70\% of the statistical error, and no single term of this budget dominates. End-to-end simulations with the real geometry of the sample recover the injected $\gppn$ with a bias of $+0.018$ to $+0.021$, and the 68\% intervals cover the truth in 77--80\% of the simulations (Fig.~\ref{fig:mocks}). These simulations test the analysis within the constant-anisotropy model. A score test shows that the mismatch between simulations and likelihood is largest for the anisotropy parameters and propagates to $\gppn$ as only $+0.006\pm0.004$. The remainder arises from marginalizing over the weakly constrained anisotropy population and depends on its unknown true value, so we include it as a systematic error rather than correct for it (Sec.~\ref{sec:methods}). Rows of Fig.~\ref{fig:robust} that change the model rather than an uncertain input, such as separate mean slopes or the omission of the selection weight, are not included in the budget.

\section{What integral-field follow-up of Euclid lenses would add}

\begin{figure*}
\centering
\includegraphics[width=0.75\textwidth]{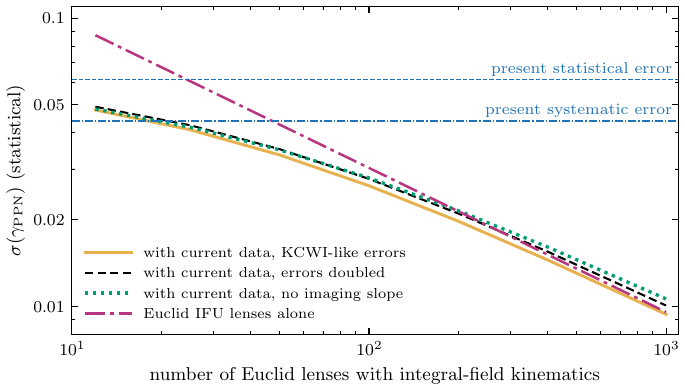}
\caption{Forecast precision for integral-field follow-up of Euclid lenses. Statistical error of $\gppn$ when $N$ Euclid lenses with KCWI-like kinematic profiles, spectroscopic source redshifts and imaging slopes are added to the present data (solid orange), with kinematic errors doubled (dashed black) and without imaging slopes (dotted green), and for the Euclid lenses alone (dash-dotted magenta). The dashed blue line marks the present statistical error (posterior standard deviation) and the dash-dotted blue line the present systematic error.}
\label{fig:forecast}
\end{figure*}

The analysis above identifies spatially resolved kinematics as the information that limits the test. The first Euclid data release alone contains about 15\,000 high-confidence lens candidates\cite{Euclid:2026ulx}, and 84\% of the Euclid lenses in our sample have Einstein radii above $0.9''$, large enough to be resolved by integral-field spectrographs on large ground-based telescopes. We forecast the precision that integral-field follow-up of such lenses would give, using our own likelihood on simulated lenses that keep the redshifts, Einstein radii and light profiles of the present Euclid sample and receive KCWI-like kinematic profiles, spectroscopic source redshifts and slope measurements from lens modelling (Sec.~\ref{sec:methods}). Fig.~\ref{fig:forecast} shows the result. Adding 100 such lenses to the present data reduces the statistical error from 0.061 to 0.026, below the present systematic error, and 1000 lenses reduce it to 0.009. Doubling the kinematic measurement errors or dropping the imaging slopes changes these numbers by less than 15\%. The information per lens is limited by the intrinsic scatter of the velocity dispersions about the power-law model, 6.8\% in the present data, rather than by the measurement errors, so the precision approaches an inverse-square-root scaling with the number of lenses. Above about 200 lenses the Euclid lenses alone carry the constraint. The source redshifts can come from DESI itself, whose single-fiber search has found 4110 lens candidates with the lens and source redshifts and the lens velocity dispersion measured in one spectrum\cite{DESI:2025tvs}. Only two of them coincide with lenses of the first Euclid data release, but the overlap will grow with later releases, and Euclid imaging can then confirm and model these systems. The forecast is statistical and keeps the anisotropy family fixed. A test at the per-cent level would further require velocity dispersions calibrated to about 0.25\%, since $\delta\gppn\simeq4\,\delta\sigma/\sigma$, a control of the anisotropy family and of the axisymmetric correction at the same level, and an independent determination of $\lint$.

\section{Methods}\label{sec:methods}

\subsection{Lens samples}
We refer to the lenses selected from the public tables of the TDCOSMO release as the TDCOSMO lenses. They are 34 SLACS and 16 SL2S galaxy--galaxy lenses with known source and lens redshifts, power-law slopes from imaging\cite{Tan:2023zbs,Sheu:2024sjd} and single-aperture velocity dispersions\cite{TDCOSMO:2025dmr}. The TDCOSMO analysis itself applies further cuts and retains 15 external lenses, 13 of which are in our sample. Twelve SLACS lenses have KCWI profiles in six or seven radial annuli with full covariance matrices, which include a systematic term of 0.8--1.0\% from the choice of stellar templates\cite{Knabel:2024ogk}. We use the single or double Sérsic light profiles of the TDCOSMO release. The Euclid sample starts from the 265 grade A and B lens candidates of the first Euclid strong-lens catalogue\cite{Euclid:2026ulx} that have DESI or SDSS velocity dispersions\cite{DESI:2025fxa,Moustakas:2026gzf} between 75 and 465 km\,s$^{-1}$ with a fractional error below 0.25 (DESI) or between 60 and 450 km\,s$^{-1}$ with a fractional error below 0.35 (SDSS). We keep candidates with $\theta_{\rm E}\le3''$, Sérsic index $n<9.5$ and effective radius $R_{\rm eff}\le8''$, which leaves 228 lenses, 156 with DESI as primary spectrum and 72 with SDSS only. Einstein radii and their errors are taken from the ECLIPSE lens-modelling pipeline\cite{Euclid:2026pqt}. Twenty-one have both a DESI and an SDSS or BOSS dispersion. Source redshifts are unknown and are marginalized. We select on the discovery grade and not on the outcome of the lens modelling. Of the 228 candidates, 186 pass the lens-model criterion of the catalogue, i.e., their model is judged successful or without consensus. The other 42 are 33 modelling failures, seven lenses with several deflector galaxies and two double-source-plane lenses, for which our single power-law deflector is a poor description.

\subsection{Hierarchical model}
For lens $i$ the projected mass is a power law, which describes the total density profiles of massive ellipticals near their Einstein radii\cite{Auger:2010va,Shajib:2020ywe}, with slope $\gamma_i$ drawn from a normal population with mean $\gamma_0+\alpha_z(z_{{\rm l},i}-0.4)$ and width $\sigma_\gamma$, truncated to $1.35\le\gamma_i\le2.65$, which allows for a redshift evolution of the slope, as studied in lens samples\cite{Sonnenfeld:2013xga,Cui:2017idf}. The orbital anisotropy is either constant within each galaxy, $\beta_i$, drawn from a normal population with mean $\beta_0$ and width $\sigma_\beta$ truncated to $-0.5\le\beta\le0.95$, or of Osipkov--Merritt form with one anisotropy radius $r_{\rm ani}=a_{\rm ani}R_{\rm eff}$ per galaxy and $a_{\rm ani}$ drawn from a truncated normal on $0.1\le a_{\rm ani}\le5$. The predicted dispersion is
\begin{equation}
\begin{split}
\sigma^2={}&\frac{2}{1+\gppn}\,\lint\,(1-\kext)\,\frac{c^2}{4\pi}\frac{D_{\rm s}}{D_{\rm ls}}\,\theta_{\rm E}\\
&\times J(\gamma_i,\beta_i,\theta_{\rm E},\mathrm{light},\mathrm{aperture},\mathrm{PSF}),
\end{split}
\label{eq:sigma}
\end{equation}
where $J$ is the dimensionless luminosity-weighted line-of-sight dispersion in the aperture or annulus, convolved with the seeing. Each observed dispersion scatters about the prediction with its measurement error and a fractional intrinsic scatter $\sigma_{\rm int}$ for the TDCOSMO lenses and $\sigma_{\rm int,E}$ for the Euclid lenses, which also absorbs the Einstein-radius error. For KCWI annuli this fractional term is fully correlated within a galaxy. The DESI dispersions carry an additive offset $\delta\sigma_{\rm DESI}$. Distance ratios use a flat $\Lambda$CDM background with $\Omega_{\rm m}=0.2975$ from DESI DR2\cite{DESI:2025zgx}, and $\lint=1$ throughout the fits.

The selection of lenses by Einstein radius correlates the slope, the anisotropy and the dispersion. We condition on the observed Einstein radius by weighting the latent quantities with the velocity dispersion function of early-type galaxies\cite{Choi:2006qg,Bernardi:2009rf} and the Jacobian $|\partial\sigma/\partial\theta_{\rm E}|$, normalized over the population. For Euclid lenses the source redshift is marginalized with a prior $p(z_{\rm s})\propto z_{\rm s}^{1.6}\exp[-(z_{\rm s}/z_0)^{1.5}]$ above the lens redshift, where $z_0$ depends on the source magnitude and carries a free shift with a Gaussian prior of width 0.15, multiplied by a detection probability in Einstein radius and source redshift. The likelihood of the Euclid dispersions is normalized over the window 75--465 km\,s$^{-1}$ of the primary aperture. It does not model the cut on the fractional error or the selection of the second aperture. These simplifications and the 42 candidates without an adequate lens model affect the Euclid part of the likelihood, i.e., mainly the DESI offset and the comparison of the mean slopes of the two samples. The TDCOSMO lenses alone, which are independent of them, give $\gppn=0.914^{+0.063}_{-0.060}$ for constant anisotropy. The TDCOSMO lenses use the conditional distribution of the slope given the imaging measurement. Slopes, anisotropies and source redshifts are integrated on deterministic grids. The priors on the ten free parameters are listed in Table~\ref{tab:priors}, and quoted intervals are the 16th and 84th percentiles. We verified at twelve posterior points (three for the point-spread-function rule below) that grids at least four times denser change the log-likelihood by less than 0.05.

\begin{table*}
\centering
\caption{Free parameters, priors and posteriors. Priors are uniform within the given ranges, except the shift of the source-redshift scale $z_0$, which has a Gaussian prior of width 0.15 truncated to the range given. The range of $\gppn$ is given in true units. Posteriors are medians with 16th and 84th percentiles. For Osipkov--Merritt anisotropy the two anisotropy parameters are the mean $\mu_a$ and width $\sigma_a$ of the population of $a_{\rm ani}=r_{\rm ani}/R_{\rm eff}$.}
\label{tab:priors}
\begin{tabular}{llll}
\hline
Parameter & Prior range & Constant anisotropy & Osipkov--Merritt \\
\hline
$\gppn$ & $[0.33,1.93]$ & $0.926^{+0.063}_{-0.057}$ & $1.072^{+0.071}_{-0.071}$ \\
$\gamma_0$ & $[1.6,2.5]$ & $2.056^{+0.040}_{-0.035}$ & $2.068^{+0.040}_{-0.034}$ \\
$\alpha_z$ & $[-1,1]$ & $0.054^{+0.148}_{-0.135}$ & $0.035^{+0.161}_{-0.143}$ \\
$\sigma_\gamma$ & $[0.03,0.35]$ & $0.199^{+0.026}_{-0.022}$ & $0.209^{+0.029}_{-0.024}$ \\
$\beta_0$ ($\mu_a$) & $[-0.48,0.93]$ ($[0.15,4.9]$) & $-0.146^{+0.214}_{-0.223}$ & $3.30^{+1.12}_{-1.43}$ \\
$\sigma_\beta$ ($\sigma_a$) & $[0.08,0.80]$ ($[0.3,3.0]$) & $0.430^{+0.220}_{-0.197}$ & $1.91^{+0.76}_{-0.91}$ \\
$\sigma_{\rm int}$ & $[0,0.25]$ & $0.068^{+0.015}_{-0.013}$ & $0.062^{+0.015}_{-0.013}$ \\
$\delta\sigma_{\rm DESI}$ (km\,s$^{-1}$) & $[-40,60]$ & $24.6^{+5.0}_{-4.9}$ & $25.2^{+4.9}_{-4.8}$ \\
$z_0$ shift & $[-0.6,0.6]$ & $-0.035^{+0.108}_{-0.098}$ & $-0.038^{+0.107}_{-0.100}$ \\
$\sigma_{\rm int,E}$ & $[0,0.25]$ & $0.031^{+0.027}_{-0.021}$ & $0.034^{+0.027}_{-0.024}$ \\
\hline
\end{tabular}
\end{table*}

\subsection{Stellar dynamics}
$J$ is computed from the spherical anisotropic Jeans equation\cite{Mamon:2004xk} for each Sérsic component and combined with the light fractions in the aperture, using Chebyshev emulators that agree with the exact integrals to better than $6\times10^{-4}$ for single apertures and $2.5\times10^{-3}$ for KCWI annuli. The prediction is multiplied by the axisymmetric correction $\sigma_{\rm axi}/\sigma_{\rm sph}$ of the TDCOSMO release\cite{Huang:2025vcw}, which was forward-modelled with axisymmetric Jeans models\cite{Cappellari:2008kd} over inclinations and intrinsic shapes given the observed axis ratio. TDCOSMO has since modelled the resolved kinematics of time-delay lenses with axisymmetric models directly\cite{TDCOSMO:2026dxn}. We use its mean for each annulus of the 11 KCWI lenses and for the apertures of the two SL2S lenses that have a dedicated factor, and the mean factor of the release, 0.985, for the other TDCOSMO lenses, and add the scatter of the factor to the fractional error. The factor is not applied to the Euclid lenses. The KCWI point-spread function is marginalized for each lens over a normal distribution of width $0.12''$ about the catalogue value with a seven-point Gauss--Hermite rule. Replacing our KCWI predictions by the Galkin grids of the TDCOSMO release, which require a fixed point-spread function, changes $\gppn$ by 0.003 relative to our analysis with the same fixed point-spread function.

\subsection{Line-of-sight structure and calibration}
For 31 SLACS lenses we use the TDCOSMO distributions of $\kext$ for each lens, and for the others the population mean and scatter, 0.026 and 0.059. The mean enters Eq.~(\ref{eq:sigma}) and the scatter the fractional error. The DESI offset is constrained by the 21 dual-aperture lenses, whose direct weighted mean difference is $31.5\pm7.7$ km\,s$^{-1}$. The hierarchical fit gives $\delta\sigma_{\rm DESI}=24.6^{+5.0}_{-4.9}$ km\,s$^{-1}$.

\subsection{Anisotropy families and model averaging}
The constant and Osipkov--Merritt fits have the same number of free parameters. We find the maximum likelihood of each from 3000 posterior samples refined by a Nelder--Mead search within the prior, and weight the two posteriors by $\exp(\ln L_{\max})$, which corresponds to the Bayesian information criterion for equal parameter counts. The families are not nested and their anisotropy hyperparameters are largely determined by the priors, so these weights are indicative, and the main text gives the sensitivity of the result to them. The weights are 0.979 and 0.021. The quoted result uses exact weighted quantiles of the two-chain mixture.

\subsection{Sampling, blinding and analysis history}
We sample the ten parameters with the affine-invariant ensemble sampler \texttt{emcee}\cite{Foreman-Mackey:2012any} using 64 walkers until the chain length exceeds 100 autocorrelation times and the autocorrelation time has stabilized, discard two autocorrelation times and thin by half of one. All runs on the data satisfy this criterion with acceptance fractions of 0.31--0.44. During the analysis $\gppn$ carried a hidden offset drawn uniformly from $[-0.2,0.2]$. After unblinding, an independent review of the analysis led us to converge the slope quadrature, add the external convergence, marginalize the KCWI point-spread function, implement Osipkov--Merritt anisotropy with one physical anisotropy radius per galaxy and adopt the axisymmetric correction. These changes were made for reasons unrelated to the value of $\gppn$, and they moved the result from 1.005 to 0.927. The external convergence and the axisymmetric correction each lowered it by 0.04--0.05, and the other changes together moved it by less than 0.02. The spherical result is reported in Fig.~\ref{fig:robust}.

\subsection{Validation with simulations}
We generated three ensembles of 30 realizations that reproduce the real sample, with the TDCOSMO lenses keeping their geometry, light profiles, KCWI annuli and covariances, and true slopes and anisotropies drawn from the population conditioned on the Einstein radius. Dispersions were computed with exact Jeans integrals. The ensembles injected $\gppn=0.90$ and 1.0 with a reference population, and $\gppn=1.0$ with the population at the posterior medians of the data. They share the same random seeds, so their biases are correlated, and they use the spherical model with constant anisotropy in both simulation and fit. The posterior medians are biased by $+0.019\pm0.008$, $+0.021\pm0.009$ and $+0.018\pm0.009$, and the 68\% intervals cover the truth in 80\%, 80\% and 77\% of the realizations. In a score test on 300 realizations the expected score of the likelihood at the true parameters differs from zero most strongly for the anisotropy parameters, up to $4.8$ standard errors, and by about 3 standard errors for the shift of the Euclid source-redshift scale and the Euclid scatter, which indicates a mismatch between the exact Jeans integrals of the simulations and the approximations made in the likelihood. Propagated with the full Fisher matrix, it biases the maximum-likelihood $\gppn$ by $+0.006\pm0.004$. The remaining offset of the posterior median, up to about $+0.015$, is a projection effect of marginalizing over the weakly constrained anisotropy population and enters the systematic budget.

\subsection{Systematic-error budget}
We estimate errors not covered by the posterior by importance reweighting or by dedicated runs. The sensitivities to the KCWI and single-aperture calibration, the point-spread function and the slopes were obtained by reweighting the chain of the spherical analysis, and the cosmological shifts by reweighting the baseline with axisymmetric correction factors. A 0.9\% coherent change of the KCWI dispersions, the size of the template systematic\cite{Knabel:2024ogk,Knabel:2025ynk}, shifts $\gppn$ by 0.017, a 1.7\% offset between single-aperture and KCWI dispersions, the uncertainty of their measured ratio for 14 common lenses, by 0.017, a 0.5\% change of the axisymmetric factor by 0.015, a $0.1''$ change of the mean KCWI point-spread function by 0.014, a 0.03 coherent offset of the imaging slopes by 0.012, and the choice between mean and median external convergence by 0.014. Distance ratios computed in the $w_0w_a$CDM backgrounds preferred by DESI DR2 with the Pantheon+, DES and Union3.1 supernovae\cite{Brout:2022vxf,DES:2025sig,Hoyt:2026fve} shift $\gppn$ by $+0.007$ to $+0.015$. Together with the projection effect, the Euclid source-redshift prior and the numerical accuracy, the budget sums to 0.044 in quadrature.

\subsection{Forecast for integral-field follow-up of Euclid lenses}
We simulated lenses that resample, with replacement, the 191 Euclid lenses of our sample with $\theta_{\rm E}\ge0.9''$, keeping their lens redshifts, Einstein radii and errors, Sérsic light profiles and the population distribution of the external convergence. Each lens receives a spectroscopic source redshift drawn from our source-redshift prior, an imaging slope with an error of 0.05 and a KCWI-like profile, with the annuli and fractional covariance of a randomly chosen KCWI lens scaled to the dispersion of the simulated lens and a point-spread function of $0.8''$. True slopes, anisotropies and dispersions are drawn as in our simulation ensembles, with the population at the posterior medians of the data and $\gppn=1$. For 800 simulated lenses in each of three scenarios, the baseline above, kinematic errors doubled and slopes uninformative (error of 1.0), we computed the score of the log-likelihood of each lens with respect to $\gppn$ and the six population parameters of the slope, anisotropy and scatter by central differences at the true values. The mean outer product of the scores is the Fisher matrix per lens, $\bar F$. The precision for $N$ additional lenses is $\sigma(\gppn)=[(F_0+N\bar F)^{-1}]^{1/2}_{\gppn\gppn}$, where $F_0$ is the inverse covariance of the present posterior over the same parameters. Halving or doubling the difference steps changes the forecast by less than 0.02\%, the condition number of $\bar F$ is below $10^4$, and bootstrap resampling of the lenses gives a scatter of 0.0006. In our simulation ensembles with the reference population the same Fisher estimate gives 0.057 against posterior widths of about 0.060, and for the population of the data the posterior widths are about 0.067, so the forecast may be optimistic by 5--15\%. It is statistical only, assumes spherical dynamics with constant anisotropy in both simulation and fit, and keeps $\lint=1$.

\section{Conclusions}

We have asked whether strong lensing combined with spatially resolved stellar kinematics can test general relativity in massive galaxies once the dominant systematic effects are controlled. The data measure the ratio of lensing to dynamical mass, $(1+\gppn)/(2\lint)$, to 3.2\% (statistical), consistent with unity at $1.1\sigma$ (statistical). For pure power-law deflectors this is a test of $\gppn$ with a precision of 7\% (statistical) and 8\% including the systematic budget for the adopted anisotropy weights, consistent with general relativity. Osipkov--Merritt anisotropy alone, disfavoured by $\Delta\ln L=3.8$, gives $1.07\pm0.07$, and a test of $\gppn$ is therefore equally a test of whether the lens galaxies are pure power laws. If general relativity holds, the result corresponds to an internal mass sheet of $\lint=1.04\pm0.03\,(\mathrm{stat})\pm0.02\,(\mathrm{sys})$, which would raise the Hubble constant inferred from power-law models of similar time-delay lenses by $4\pm4$\%\cite{TDCOSMO:2025dmr,Qi:2026bmy,Song:2025ddm}. For Osipkov--Merritt anisotropy the change has the opposite sign. The transfer to time-delay lenses is not direct, because selection effects are expected to give galaxy--galaxy lenses larger mass-sheet components than lensed quasars\cite{Li:2024mnp}.

Two further conclusions concern the method. The dynamical model of the deflectors, i.e., their axisymmetry and the family of orbital anisotropy, moves $\gppn$ by amounts comparable to the statistical error, so galaxy-scale tests must model it explicitly. Euclid lenses, which here serve as a consistency test, can reduce the statistical error below the present systematic error once integral-field kinematics and source redshifts are obtained for about a hundred of them. An independent determination of $\lint$, from stellar population models, from resolved kinematics at larger radii or from time-delay lenses whose distances are calibrated by standard sirens\cite{Schutz:1986gp,Qi:2026bmy}, would then separate the test of gravity from the mass profile. The last route will become more precise with the next generation of gravitational-wave detectors, for which a sub-per-cent Hubble constant is forecast from sirens combined with galaxy surveys\cite{Song:2022siz} or with 21\,cm intensity mapping\cite{Jin:2021pcv}.

\begin{acknowledgments}
This work was supported by the National Natural Science Foundation of China (Grant Nos. 12675064, 12533001, 12575049, 12473001, 12305068, and 12305069), the National SKA Program of China (Grant Nos. 2022SKA0110200 and 2022SKA0110203), the China Manned Space Program (Grant No. CMS-CSST-2025-A02), and the Programme of Introducing Talents of Discipline to Universities (Grant No. B16009).

We thank the TDCOSMO collaboration for making their lens data, kinematic measurements and dynamical corrections public. This work has made use of the Euclid DR1 data from the \textit{Euclid} mission of the European Space Agency (ESA), 2026, \url{https://doi.org/10.57780/esa-d079c51}\cite{EuclidDR1data}.

This research used data obtained with the Dark Energy Spectroscopic Instrument (DESI). DESI construction and operations is managed by the Lawrence Berkeley National Laboratory. This material is based upon work supported by the U.S. Department of Energy, Office of Science, Office of High-Energy Physics, under Contract No. DE--AC02--05CH11231, and by the National Energy Research Scientific Computing Center, a DOE Office of Science User Facility under the same contract. Additional support for DESI was provided by the U.S. National Science Foundation (NSF), Division of Astronomical Sciences under Contract No. AST-0950945 to the NSF's National Optical-Infrared Astronomy Research Laboratory; the Science and Technology Facilities Council of the United Kingdom; the Gordon and Betty Moore Foundation; the Heising-Simons Foundation; the French Alternative Energies and Atomic Energy Commission (CEA); the National Council of Humanities, Science and Technology of Mexico (CONAHCYT); the Ministry of Science and Innovation of Spain (MICINN), and by the DESI Member Institutions: \url{www.desi.lbl.gov/collaborating-institutions}. The DESI collaboration is honored to be permitted to conduct scientific research on I'oligam Du'ag (Kitt Peak), a mountain with particular significance to the Tohono O'odham Nation. Any opinions, findings, and conclusions or recommendations expressed in this material are those of the author(s) and do not necessarily reflect the views of the U.S. National Science Foundation, the U.S. Department of Energy, or any of the listed funding agencies.

Funding for the SDSS and SDSS-II has been provided by the Alfred P. Sloan Foundation, the Participating Institutions, the National Science Foundation, the U.S. Department of Energy, the National Aeronautics and Space Administration, the Japanese Monbukagakusho, the Max Planck Society, and the Higher Education Funding Council for England. The SDSS Web Site is \url{http://www.sdss.org/}. The SDSS is managed by the Astrophysical Research Consortium for the Participating Institutions. The Participating Institutions are the American Museum of Natural History, Astrophysical Institute Potsdam, University of Basel, University of Cambridge, Case Western Reserve University, University of Chicago, Drexel University, Fermilab, the Institute for Advanced Study, the Japan Participation Group, Johns Hopkins University, the Joint Institute for Nuclear Astrophysics, the Kavli Institute for Particle Astrophysics and Cosmology, the Korean Scientist Group, the Chinese Academy of Sciences (LAMOST), Los Alamos National Laboratory, the Max-Planck-Institute for Astronomy (MPIA), the Max-Planck-Institute for Astrophysics (MPA), New Mexico State University, Ohio State University, University of Pittsburgh, University of Portsmouth, Princeton University, the United States Naval Observatory, and the University of Washington.

Funding for SDSS-III has been provided by the Alfred P. Sloan Foundation, the Participating Institutions, the National Science Foundation, and the U.S. Department of Energy Office of Science. The SDSS-III web site is \url{http://www.sdss3.org/}. SDSS-III is managed by the Astrophysical Research Consortium for the Participating Institutions of the SDSS-III Collaboration including the University of Arizona, the Brazilian Participation Group, Brookhaven National Laboratory, Carnegie Mellon University, University of Florida, the French Participation Group, the German Participation Group, Harvard University, the Instituto de Astrofisica de Canarias, the Michigan State/Notre Dame/JINA Participation Group, Johns Hopkins University, Lawrence Berkeley National Laboratory, Max Planck Institute for Astrophysics, Max Planck Institute for Extraterrestrial Physics, New Mexico State University, New York University, Ohio State University, Pennsylvania State University, University of Portsmouth, Princeton University, the Spanish Participation Group, University of Tokyo, University of Utah, Vanderbilt University, University of Virginia, University of Washington, and Yale University.
\end{acknowledgments}

\section*{Data Availability}

The TDCOSMO 2025 lens data, the Euclid strong-lens catalogue and the DESI and SDSS spectra used here are public\cite{TDCOSMO:2025dmr,Euclid:2026ulx,DESI:2025fxa}. The posterior samples of all runs will be made available upon publication. The analysis code will be released upon publication.

\section*{Conflicts of Interest}

The authors declare no conflict of interest.

\section*{AI Use Disclosure}

The authors conceived the study, formulated the physical models and statistical methodology, and directed all stages of the analysis and scientific interpretation. During the preparation of this work, the authors used generative AI tools (including Anthropic's Claude Opus 5.5 and Claude Opus 5.6) under direct supervision strictly as assistive aids for language polishing, routine code implementation, and supplementary consistency checks. All analytical derivations, numerical pipelines, results, figures, and cited references were independently inspected, verified, and finalized by the authors, who take full responsibility for the scientific content and conclusions of this work.

\bibliographystyle{apsrev4-2}
\bibliography{refs}

\end{document}